\documentclass[sigconf,nonacm]{acmart}
\csname @ACM@balancefalse\endcsname
\setcopyright{none}
\renewcommand\footnotetextcopyrightpermission[1]{}
\usepackage{booktabs}
\usepackage{array}
\usepackage{xurl}
\newcommand{\AncChatMax}{0.17}
\newcommand{\AncChatMin}{0.14}
\newcommand{\AncExcessMaxPP}{71}
\newcommand{\AncExcessMinPP}{28}
\newcommand{\AncJoinedMax}{0.76}
\newcommand{\AncJoinedMin}{0.73}
\newcommand{\AncObservedPct}{22}
\newcommand{\AncSamePersonCI}{[6.6, 16.9]}
\newcommand{\AncSamePersonPP}{+11.6}
\newcommand{\AuditN}{30}
\newcommand{\AuditSimN}{24}
\newcommand{\CtlActivePct}{6.0}
\newcommand{\CtlAfterPct}{14.2}
\newcommand{\CtlDistancePct}{3.1}
\newcommand{\CtlMinusActiveCI}{[4.1, 12.1]}
\newcommand{\CtlMinusActivePP}{+8.1}
\newcommand{\CtlMinusDistanceCI}{[7.7, 14.4]}
\newcommand{\CtlMinusDistancePP}{+11.0}
\newcommand{\CtlMinusPlaceboCI}{[9.5, 17.0]}
\newcommand{\CtlMinusPlaceboPP}{+13.1}
\newcommand{\CtlPlaceboPct}{1.0}
\newcommand{\GfChatCheckMax}{0.003}
\newcommand{\GfEmptyDsAllPct}{64.2}
\newcommand{\GfEmptyGptAllPct}{49.4}
\newcommand{\GfOrigDsAllPct}{96.7}
\newcommand{\GfOrigGptAllPct}{92.6}
\newcommand{\GsRealGroundedPct}{33}
\newcommand{\GsRealPrimaryPct}{18}
\newcommand{\HumanGroundedKappa}{0.75}
\newcommand{\HumanGroundedKappaCI}{[0.64, 0.83]}
\newcommand{\HumanGroundedOPct}{31}
\newcommand{\HumanPrimaryKappa}{0.56}
\newcommand{\HumanPrimaryKappaCI}{[0.43, 0.69]}
\newcommand{\HumanPrimaryOPct}{18}
\newcommand{\HumanPrimarySensPct}{52}
\newcommand{\HumanPrimarySpecPct}{98}
\newcommand{\HumanSecondSpecPct}{48}
\newcommand{\NaiveRealPct}{35}
\newcommand{\NaiveStrangerPct}{36}
\newcommand{\ORealPct}{13.8}
\newcommand{\OStrangerPct}{0.6}
\newcommand{\PairedPrePct}{16.5}
\newcommand{\PairedRealPct}{14.2}
\newcommand{\PairedShamPct}{5.6}
\newcommand{\PrevC}{53}
\newcommand{\PrevD}{3}
\newcommand{\PrevO}{18}
\newcommand{\PrimaryDrawAgreeMaxPct}{95.1}
\newcommand{\PrimaryDrawAgreeMinPct}{89.7}
\newcommand{\RealMinusShamCI}{[4.6, 12.5]}
\newcommand{\RealMinusShamPP}{8.6}
\newcommand{\RecallFlipPct}{2.2}
\newcommand{\HEighteen}{10.5}
\newcommand{\HOPlant}{18.4}
\newcommand{\HOPlantCI}{[9.6, 26.9]}
\newcommand{\HOPlantRecA}{1.0}
\newcommand{\HOPlantRecB}{19.4}
\newcommand{\HONull}{0.2}
\newcommand{\HONullCI}{[$-$1.1, 1.3]}
\newcommand{\HONullCIn}{[$-$0.7, 0.8]}
\newcommand{\FinalWindow}{October 5 through November 29, 2026}
\newcommand{\PilotDS}{+0.313}
\newcommand{\PilotDSCI}{[+0.216, +0.419]}
\newcommand{\PilotDSNone}{18.5}
\newcommand{\PilotGO}{+0.418}
\newcommand{\PilotGOCI}{[+0.243, +0.509]}
\newcommand{\PilotGONone}{18.3}
\newcommand{\PilotDSCont}{77}
\newcommand{\PilotGOSrch}{37}
\newcommand{\PilotRealCont}{34}
\newcommand{\PilotRealSrch}{14}
\newcommand{\CfBrierA}{0.684}
\newcommand{\CfBrierHGB}{0.691}
\newcommand{\CfBrierRate}{0.715}
\newcommand{\CfBrierMarg}{0.742}
\newcommand{\CfARate}{$-$0.032}
\newcommand{\CfARateCI}{[$-$0.038, $-$0.025]}
\newcommand{\CfAHGB}{$-$0.008}
\newcommand{\CfAHGBCI}{[$-$0.012, $-$0.003]}
\newcommand{\CfAMarg}{$-$0.058}
\newcommand{\CfAMargCI}{[$-$0.066, $-$0.049]}
\newcommand{\PilotBrDS}{1.078}
\newcommand{\PilotBrGO}{1.183}
\newcommand{\PilotBrMarg}{0.766}
\newcommand{\PScBrP}{0.837}
\newcommand{\PScBrMarg}{0.762}
\newcommand{\CfShareGap}{0.011}
\newcommand{\HOLinked}{16.9}
\newcommand{\HOPlacebo}{5.0}
\newcommand{\HOHEighteen}{12.0}
\newcommand{\HOHEighteenCI}{[9.2, 13.5]}
\newcommand{\HOSilentAnyOff}{70}
\newcommand{\ArmDSNoneO}{0}
\newcommand{\ArmGONoneO}{1}
\newcommand{\ArmGONoneN}{87}
\newcommand{\ArmMiNoneN}{43}
\newcommand{\PScaleMarg}{+0.075}
\newcommand{\PScaleMargCI}{[+0.041, +0.111]}
\newcommand{\PScaleRate}{+0.095}
\newcommand{\PScaleRateCI}{[+0.062, +0.132]}
\newcommand{\PRelP}{0.101}
\newcommand{\PRelRate}{0.010}
\newcommand{\FragDS}{0.56}
\newcommand{\FragGO}{0.86}
\newcommand{\FragMi}{0.49}
\newcommand{\HSOwnBrier}{+0.018}
\newcommand{\HSOwnBrierCI}{[+0.006, +0.031]}
\newcommand{\ShAminus}{$-$0.043}
\newcommand{\ShAminusCI}{[$-$0.053, $-$0.033]}
\newcommand{\DetSh}{0.0}
\newcommand{\DetShCat}{0.0}
\newcommand{\DetShRecB}{1.0}
\newcommand{\DetShRecA}{1.0}
\newcommand{\DetSw}{1.2}
\newcommand{\DetSwCat}{0.8}
\newcommand{\DetSwRecB}{2.2}
\newcommand{\DetSwRecA}{1.0}
\newcommand{\DetAct}{1.0}
\newcommand{\DetActCat}{$-$0.1}
\newcommand{\DetActRecB}{2.3}
\newcommand{\DetActRecA}{1.3}
\newcommand{\ShSame}{1.9}
\newcommand{\IxXSh}{0.1}
\newcommand{\IxXPlant}{18.9}
\newcommand{\IxXPlantCI}{[8.6, 26.4]}
\newcommand{\IxXNull}{$-$0.2}
\newcommand{\IxXNullCI}{[$-$3.1, 1.1]}
\newcommand{\IxLSh}{0.5}
\newcommand{\IxLPlant}{$-$0.5}
\newcommand{\IxLNull}{$-$0.3}
\newcommand{\IxLNullCI}{[$-$1.8, 0.7]}
\newcommand{\XAucThreeChangedPct}{25}
\newcommand{\XAucThreeNewEmptyDsExcess}{23}
\newcommand{\XAucThreeNewEmptyDsExcessCI}{[9, 37]}
\newcommand{\XAucThreeNewEmptyGptChat}{+0.01}
\newcommand{\XAucThreeNewEmptyGptChatCI}{[$-$0.07, 0.10]}
\newcommand{\XAucThreeNewEmptyGptExcess}{8}
\newcommand{\XAucThreeNewEmptyGptJoinedCI}{[0.07, 0.48]}
\newcommand{\XAucThreeNewEmptyGptJoinedHist}{+0.18}
\newcommand{\XAucThreeNewEmptyGptJoinedHistCI}{[$-$0.09, 0.42]}
\newcommand{\XAucThreeNewOrigDsExcess}{56}
\newcommand{\XAucThreeNewOrigDsExcessCI}{[45, 66]}
\newcommand{\XAucThreeNewOrigGptExcess}{51}
\newcommand{\XAucThreeNewOrigGptExcessCI}{[40, 63]}
\newcommand{\XAucThreeNewReal}{41}
\newcommand{\XAucThreeNewRealCI}{[30, 52]}
\newcommand{\XAucTwoPrevCohortLow}{24}
\newcommand{\XAucTwoPrevCohortLowCI}{[18, 30]}
\newcommand{\XAucTwoPrevCohortUp}{41}
\newcommand{\XAucTwoPrevCohortUpCI}{[34, 47]}
\newcommand{\XAucTwoPrevFrame}{32}
\newcommand{\XAucTwoPrevFrameCI}{[24, 40]}
\newcommand{\XShTwoBr}{$-$0.030}
\newcommand{\XShTwoBrCI}{[$-$0.052, $-$0.008]}
\newcommand{\XShTwoBrP}{0.0057}
\newcommand{\XShTwoDraws}{200}
\newcommand{\XShTwoAMinusStratHGB}{$-$0.017}
\newcommand{\XShTwoAMinusStratHGBCI}{[$-$0.028, $-$0.009]}
\newcommand{\XShTwoNullReps}{200}
\newcommand{\XShThreeShProdDAUC}{0.010}
\newcommand{\XShThreeShProdDAUCCI}{[0.004, 0.017]}
\newcommand{\XShThreeShLikGain}{0.53}
\newcommand{\XShThreeShLikGainCI}{[0.08, 1.25]}
\newcommand{\XShThreeShAUCXB}{0.510}
\newcommand{\XShFiveProperHFHundredNHundredPow}{0}
\newcommand{\XShFiveGainFHundred}{38}
\newcommand{\XShFiveGainFHundredCI}{[17, 61]}
\newcommand{\XShFiveDenomFHundred}{41}
\newcommand{\XShFiveDenomFHundredCI}{[18, 65]}
\newcommand{\XShFiveShareFHundred}{92}
\newcommand{\XShFiveSwapShareFHundred}{89}
\newcommand{\XShTwoPrefixObs}{$-$0.007}
\newcommand{\XShTwoPrefixObsCI}{[$-$0.031, 0.019]}
\newcommand{\XPrRealNone}{18}
\newcommand{\XPrDSONone}{0}
\newcommand{\XPrDSNNone}{71}
\newcommand{\XPrGOONone}{0}
\newcommand{\XPrGONNone}{90}
\newcommand{\XJdSameReal}{45.0}
\newcommand{\XJdSameRealCI}{[38.1, 51.9]}
\newcommand{\XJdSamePlc}{0.5}
\newcommand{\XJdSamePlcCI}{[0.0, 1.6]}
\newcommand{\UnEmptyGptJoinedAbs}{0.28}
\newcommand{\UnEmptyGptExcessCI}{[$-$3, 20]}
\newcommand{\UnShiftMin}{0.27}
\newcommand{\UnShiftMax}{0.37}
\newcommand{\UnEmptyGptShift}{0.27}
\newcommand{\UnEmptyGptShiftCI}{[0.06, 0.49]}
\newcommand{\UnBasePredPct}{25}
\newcommand{\UnHistPredPct}{25}
\newcommand{\UnActHistAUC}{0.52}
\newcommand{\UnActHistAUCCI}{[0.37, 0.66]}
\newcommand{\UnPromptShiftDs}{32}
\newcommand{\UnPromptShiftGpt}{43}
\newcommand{\UnLLMArms}{10}
\newcommand{\UnRawDeltaMin}{0.09}
\newcommand{\UnRawDeltaMax}{0.22}
\newcommand{\UnRecalN}{four}
\newcommand{\UnRecalSearchWorseN}{three}
\newcommand{\UnAboveAUC}{0.64}
\newcommand{\UnAboveAUCCI}{[0.51, 0.75]}
\newcommand{\UnHistAUC}{0.66}
\newcommand{\UnHistAUCCI}{[0.53, 0.77]}
\newcommand{\CrReal}{51}
\newcommand{\CrRealCI}{[36, 66]}
\newcommand{\CrSim}{89}
\newcommand{\CrSimCI}{[81, 96]}
\newcommand{\CrSimMin}{87}
\newcommand{\CrSimMax}{98}
\newcommand{\NdBrierOld}{0.17}
\newcommand{\NdDraws}{22}
\newcommand{\NdReturnDrop}{5}
\newcommand{\NdJoint}{0.61}
\newcommand{\NdJointCI}{[0.35, 0.85]}
\newcommand{\NdJointLight}{0.83}
\newcommand{\NdJointHeavy}{0.22}
\newcommand{\NdBrier}{0.19}
\newcommand{\NdBrierCI}{[0.10, 0.28]}
\newcommand{\NdBrierChat}{0.05}
\newcommand{\NdBrierChatCI}{[$-$0.03, 0.12]}
\newcommand{\NdHist}{0.52}
\newcommand{\NdHistCI}{[0.25, 0.78]}
\newcommand{\NdClean}{0.48}
\newcommand{\NdCleanCI}{[0.26, 0.71]}
\newcommand{\NdCleanChat}{0.13}
\newcommand{\NdCleanChatCI}{[0.03, 0.24]}
\newcommand{\NdEarlyMin}{61}
\newcommand{\NdEarlyMax}{70}
\newcommand{\NdFullLabels}{0.30}
\newcommand{\NdFullLabelsCI}{[0.11, 0.49]}
\newcommand{\NdControlOld}{0.11}
\newcommand{\NdControlNew}{0.06}
\newcommand{\ExitGapMinutes}{30}
\newcommand{\WindowHours}{24}
\newcommand{\WindowEndHours}{48}
\newcommand{\ActiveDayMin}{3}
\newcommand{\ActiveDayMax}{10}
\newcommand{\PastePreviewChars}{300}
\newcommand{\IntervalPct}{95}
\newcommand{\PanelYear}{2026}
\newcommand{\ActorDrawLimit}{twelve}
\newcommand{\HumanLabeledExits}{two hundred}
\newcommand{\SearchCandidateLimit}{eight}
\newcommand{\LongExitGapMinutes}{60}
\newcommand{\PrimaryModel}{gpt-oss-120b}
\newcommand{\DeepSeekModel}{DeepSeek V3.2}
\newcommand{\GroundedModel}{Gemini 3.1 Pro}
\newcommand{\supplementnote}{}

\begin{document}

\title[The Closed-World Fallacy in User Simulation: What Chat-Only Evaluation Misses]{The Closed-World Fallacy in User Simulation:\texorpdfstring{\\}{ }What Chat-Only Evaluation Misses}
\author{Michael Iannelli}
\affiliation{\institution{Scrunch AI}\city{New York}\country{USA}}
\email{michael@scrunchai.com}
\author{Alan Ai}
\affiliation{\institution{Scrunch AI}\city{New York}\country{USA}}
\email{alan.ai@scrunchai.com}
\renewcommand{\shortauthors}{Iannelli and Ai}

\begin{abstract}
Simulated users are usually judged only on what they do inside the chat.
But a chat is often only one part of a larger task.
People go on to search or visit other sites, and the chat log doesn't record that.
We call the assumption that the task ends with the chat the \emph{closed-world fallacy}, and we test it in a consenting panel whose assistant conversations are linked to their web activity.
People kept going after the chat stopped.
They searched for the same task within a day of 41\% of held-out chat exits, and in hours when they sent no messages, their linked searches and retailer visits ran \HOHEighteen{} points above a placebo.
Two LLMs prompted to simulate these users overshot, searching after more than 90\% of exits under our original prompts, and both forecast people's next actions worse than simple base rates.
Chat-only evaluation can hide such errors.
With a revised prompt, one of them tied the base rate when we scored only the chat, then lost by \UnEmptyGptJoinedAbs{} nats per exit once we also scored search.
What helped was knowing each person's earlier behavior.
A model given that history beat every baseline.
When we shuffled what people did outside the chat, a proper score that used the history caught the change, while three realism detectors without that history barely registered it, if at all.
We offer a checklist for validating simulators beyond the chat.
\end{abstract}


\maketitle

\section{Introduction}

Simulation has long been used to evaluate interactive retrieval systems~\cite{balog2024usersim}, and large language models (LLMs) make it easy to simulate users of conversational assistants.
To evaluate realism, researchers typically ask a judge or classifier to distinguish real from simulated users given a message or short dialog, a task that is becoming harder.
Human judges perform near chance against a fine-tuned simulator~\cite{chen2026tracer}, and a held-out discriminator achieves an AUC near 0.45 after fine-tuning~\cite{zerhoudi2026autosim}.

Suppose an assistant gives two people the same answer and neither replies.
One has what they need, while the other checks the answer with a web search and finishes the task there.
The chat log records the same ending for both.
An evaluation built on a simulator that can only write or stop therefore treats every exit without a return as the end of the task, an assumption we call the \emph{closed-world fallacy}.
Shopping shows how much that can miss: after an assistant recommends a brand, people reach its site and retailers mostly by way of search~\cite{iannelli2026prompt}, and 89\% of store visits after a recommending answer show no sign of the assistant's link~\cite{iannelli2026product}.

Chat logs are an extreme example of the incomplete records that motivate simulation, and passing a realism check based on these logs does not establish whether a simulator does what the user would have done next.
In this paper we ask what should count as evidence that a simulated user behaves like a real one.
We linked consenting participants' conversations and web activity in two studies over nonoverlapping periods (Table~\ref{tab:designs}).
In Study~1, validated LLM judges identified same-task searches in the day after an exit.
In Study~2 we forecast the first recorded event in the hour after a response under rules we fixed, or \emph{pinned}, before each analysis.

Our main findings were as follows.
\begin{enumerate}
\item Chat logs missed same-task searches even when users returned, and in chat-silent hours linked searches or retailer visits were well above a placebo (Sec.~\ref{sec:observe}).
\item Prompted LLMs lost to frequency references in both studies, and a model using each person's earlier outcomes beat every next-event reference (Sec.~\ref{sec:predict}).
\item Under their original prompts the LLMs overproduced same-task search in Study~1 and under-predicted hours with nothing recorded in the Study~2 pilot, but changing prompts moved these rates by about as much as the observed rates or more (Sec.~\ref{sec:predict}).
\item Scoring search turned a chat-only tie into a loss for one gpt-oss simulator, and detectors barely registered a shuffle of off-chat outcomes that a proper score with a better-informed reference model could tell from the real ones (Sec.~\ref{sec:evaluate}).
\end{enumerate}

\section{Related Work}

\paragraph{Search abandonment and switching.}
Although users sometimes find what they need on the results page without clicking a link~\cite{li2009}, satisfaction is only one reason for abandoning a search~\cite{diriye2012}.
Users also switch engines to verify information or broaden a search, or because the first engine failed to meet their needs~\cite{white2009,guo2011}.
Since tasks can interleave and resume across sessions~\cite{jones2008,kotov2011}, one approach to evaluation is to follow the user's subsequent actions in a session~\cite{hienert2016}.
Gholami et al.\ traced users' moves from search to assistants~\cite{gholami2026}, which in turn reshape search episodes~\cite{iannelli2026shape}.

\paragraph{Stopping criteria.}
Simulators of within-system behavior~\cite{balog2024usersim} stop, for example, at a fixed depth or a threshold for frustration or satisfaction~\cite{maxwell2015,azzopardi2024simiir3}, when satisfied or impatient~\cite{owoicho2023convsim}, or when their agenda is empty~\cite{zhang2020crs}.
In conversational recommendation a hit or a turn limit ends the simulation~\cite{wang2023ievalm}, and simulated LLM search users issue an explicit stop action~\cite{zhang2024}.
In $\tau$-bench the simulated user emits a stop token and the evaluator checks the database state~\cite{yao2025tau}.
Even when simulated agents are interviewed after they exit, the questions concern their experience inside the system~\cite{zhang2024agent4rec}.

We coded a purposive sample of \AuditN{} sources on IR simulation, conversational search and recommendation, and agent benchmarks, including workshop papers, industry tools, observational studies and position papers.
None of the \AuditSimN{} simulators, benchmarks, toolkits or industry systems followed users outside the system, although TREC iKAT came closest by carrying persona information across conversations within the benchmark~\cite{aliannejadi2025ikat}.
UXSim can operate both search and chat interfaces~\cite{zerhoudi2025uxsim}, but validation covers queries and clicks on logged results pages without comparing exits with the same person's subsequent behavior.

\paragraph{Evaluating simulated behavior.}
Prompted conversational search simulators are detectable (held-out AUC 0.84--0.94), although fine-tuning removes most of the signal~\cite{zerhoudi2026autosim}.
A trained two-sample classifier also distinguishes simulated from real customers~\cite{veyret2026customer}, and in ConvApparel a classifier using unigrams and bigrams achieves most of the full discriminator's accuracy~\cite{meshi2026}.
However, in SimEval-IR human likeness as measured by a classifier has essentially no predictive power, pooled across datasets, for whether a simulator ranks systems correctly~\cite{zerhoudi2026}.
Behavioral history is more useful than self-descriptions for simulating individuals~\cite{pourtaheri2026history}, yet in real shopping sessions the best LLM agents generate the user's actual next action about 12\% of the time when prompted and 17\% after fine-tuning~\cite{lu2026multiturn}.
Sim4IA-Bench scores next queries and utterances~\cite{kruff2026}, while in $\tau$-bench the choice of simulator changes reported agent success by up to 9 points~\cite{seshadri2026lost}.
In sales conversations, a simulator expressed about half as much resistance as the real customers who did not go on to buy~\cite{chen2026walk}.
Where these studies assess within-interface actions, purchases or downstream performance, we evaluate actions across chat and the web after a response and ask whether detectors register errors.

\section{Panel and Study Designs}
\label{sec:designs}

\paragraph{Panel.}
Our US panel records assistant conversations and web activity, including search queries.
Linking a person's records across services requires consent, which participants gave through the panel.
Study~1 covered desktop ChatGPT conversations from July through September \PanelYear, and Study~2 covered \FinalWindow{} and included several assistants on desktop and iOS.
Although a few people took part in both studies, excluding them left the held-out results of Study~2 unchanged.
The studies address different questions (Table~\ref{tab:designs}) and the second is not a replication.

\paragraph{Terminology and measures.}
A \emph{decision point} occurs after an assistant response when the user chooses what to do next, and in Study~1 we consider only \emph{exits}.
A \emph{simulator} can generate actions (an \emph{actor}) or assign probabilities to them (a \emph{forecaster}).
Our \emph{frequency reference} predicts the training frequencies of the outcomes, which we call the \emph{base rate} in Study~1 and the \emph{category shares} in Study~2.
We report rates as percentages and differences in percentage points (pp), with bootstrap intervals obtained by resampling people.
Log loss is in nats and AUC denotes the area under the ROC curve.

\begin{table}[t]
\caption{The two designs. Their decision periods do not overlap.}
\label{tab:designs}
\centering
\scriptsize
\setlength{\tabcolsep}{2pt}
\begin{tabular}{@{}>{\raggedright\arraybackslash}p{0.17\columnwidth}>{\raggedright\arraybackslash}p{0.40\columnwidth}>{\raggedright\arraybackslash}p{0.40\columnwidth}@{}}
\toprule
 & Study~1 (after an exit) & Study~2 (next event) \\
\midrule
Question & Does scoring beyond the chat change the verdict on a simulator? & Can a simulator forecast the next step, and do detectors register misfit? \\
Decision point & Exit (response followed by \ExitGapMinutes{} min without a user turn) & A response drawn uniformly from the conversation \\
Window & \WindowHours{} h & 60 min \\
Outcome & Return to the task in chat ($C$) and same-task search ($O$) & First recorded event, six ways \\
Off-chat link & LLM judges, validated against a human and a web-grounded judge & Lexical overlap with the conversation, against a placebo \\
Controls & Same person's active day and timing-matched tasks & Other person's conversation, real-versus-real split and silence plant (Sec.~\ref{sec:s2design}) \\
Score & Log loss, Brier & Six-way Brier \\
Simulators & Two LLM actors and forecasters, two prompts & Two LLM families (a third for prompt packages), panel model, constructed actors (Sec.~\ref{sec:s2design}) \\
Status & Held-out people & Pinned before running, exploratory parts marked \\
\bottomrule
\end{tabular}
\end{table}

\subsection{Study 1. Activity after a chat exit}

\paragraph{Episodes and outcomes.}
We defined an \emph{exit} as an assistant response followed by at least \ExitGapMinutes{} minutes without a user turn in that conversation.
We required a day of coverage before the conversation and after the exit.
For chat alone we recorded whether users returned to the same task with the same assistant in any thread ($C$) within \WindowHours{} hours.
For chat + search we scored $(C,O)$, where $O$ denotes a same-task search engine query within that period.

We evaluated forecasters on exits of people excluded from training (\emph{held-out forecast exits}).
For comparisons among actors we restricted these to exits on which every actor produced draws (\emph{held-out actor exits}).
For linkage comparisons we used \emph{eligible exits} with an active-day control and \emph{timing-matched exits} with an earlier conversation on another task.

\paragraph{Linking actions to tasks.}
We retrieved searches and later ChatGPT turns by similarity to a one-sentence summary of the user's turns, retaining the \SearchCandidateLimit{} most similar searches.
For the linkage comparisons in Sec.~\ref{sec:observe} we credited a search that followed several exits only to the most recent one, giving us \emph{owner-assigned} windows that end at the next exit and can only lower the count.

Since simulated days always span the full period, we compared observed and simulated behavior using \emph{unrestricted} windows that admit searches throughout the \WindowHours{} hours after the exit, subject to the \SearchCandidateLimit{}-candidate retrieval cap (Secs.~\ref{sec:predict} and~\ref{sec:evaluate} unless otherwise indicated).
This changed \XAucThreeChangedPct\% of windows, which our LLM judges relabeled in full for held-out exits and in part for training exits.

Our primary judge (\PrimaryModel) read the conversation through the final answer and classified candidates together as same-task, related or unrelated, but we counted only same-task links.
When shown full code and logs, the judge linked searches in \NaiveRealPct\% of users' own windows and \NaiveStrangerPct\% of strangers' windows, so we capped message length and showed only a preview of code and logs over \PastePreviewChars{} characters.
For the active-day control we randomly selected a day on which the same person searched, \ActiveDayMin{} to \ActiveDayMax{} days from the focal exit and at least \ActiveDayMin{} days from every exit.
Since activity occurs in bursts around exits~\cite{iannelli2026burst}, we added two controls: a different task of the same person in the same window, and the same task on the next day.

\paragraph{Simulators and scoring.}
To forecast $(C,O)$ on held-out forecast exits we used two references, the base rate (training frequencies) and person history (logistic regression on pre-exit activity).
We gave \PrimaryModel{} and \DeepSeekModel{} the full conversation and varied the added context, fitting multinomial recalibration and base-rate shrinkage on a development subset of training participants.

Simulators of chat users typically write the next message or stop, so they make no prediction about what the user does elsewhere.
We therefore prompted LLMs to list actions both in the chat and on the web, which lets us score the behavior that chat-only simulators leave out.
Each LLM acted under both its original prompt and an \emph{empty-day} prompt, and for each draw listed the actions it would take (chat, search, wait or finish) for the entire \WindowHours-hour period without intervening replies or search results.
The empty-day prompt adds \textquotedblleft{}Many people do nothing related afterwards. An empty day (no actions) is a common and valid answer.\textquotedblright{}
In the original run each actor generated up to \ActorDrawLimit{} valid draws per exit without access to the person's subsequent search behavior.
We counted generated chat as a return and smoothed the counts by adding 0.5 to each outcome.
For observed outcomes $(c,o)$, log loss in nats is $-\log P(c)-\log P(o\mid c)$.
The same judges labeled the person's subsequent search and one sampled draw containing search per actor and exit, and we applied the draw's label to the actor's other searching draws for that exit.
The primary judge, which labeled every draw, assigned the majority label to \PrimaryDrawAgreeMinPct--\PrimaryDrawAgreeMaxPct\% of an actor's searching draws per exit, and labeling draws separately by chat outcome changed the paired loss increases by at most \GfChatCheckMax{} nats.
We weighted the sampled label by the fraction of draws with search and counted draws without search as zero, holding the judged draw fixed in the bootstrap.
After the main analyses we added unrestricted windows and AUC intervals (exploratory, \IntervalPct\% intervals).

\subsection{Study 2. The next recorded event}
\label{sec:s2design}

\paragraph{Cohorts and pre-specification.}
We used a fixed hash to divide Study~2 participants into \emph{design} and \emph{held-out} cohorts and the latter into pilot, calibration and confirmation sets, using the pilot to screen simulator families.
For each held-out analysis we pinned the rule before running it.
On the confirmation set we ran the detector gate first, followed by the panel-model comparison and the linked-activity contrast (which also used the calibration set), once each, before any exploratory analyses.
Later we added whole-sample, cross-fitted and power analyses of the shuffle, a held-out run of a second prompt package and a judge's assessment of lexical links, all exploratory with \IntervalPct\% intervals (most pinned tests use 98.75\%).

\paragraph{Decision points and outcomes.}
We sampled retrospectively, drawing one response uniformly at random from all recorded assistant responses in each eligible conversation and requiring that the user had recorded web activity in the 30 days before that response.
We call everything recorded through that response the \emph{prefix}.

We classified the \emph{first recorded event} in the next 60 minutes into six categories.
For messages we distinguished between continuing the conversation (\emph{continue}) and writing in another assistant conversation (\emph{other chat}), and for web activity we distinguished searches from retailer visits and visits to other sites.
The remaining category, \emph{nothing recorded}, does not establish that the user stopped.
We call an hour a \emph{chat-silent hour} if the user sends no message to any assistant during that hour, even if the user searches or visits sites.
If a user searches at minute 5 and chats at minute 20, the first event is a search but the hour is not chat-silent.

\paragraph{Forecasters and scoring.}
The forecaster predicts which of six first events follows the participant's prefix, and we score only that one step.
We gave the LLM the last 60 items of the 30-day history before the conversation, supplying up to 120 characters and the number of minutes before the decision point for each search, site visit or earlier assistant prompt.
The prompt also included the last six conversation events through the response (up to 1{,}500 characters each) and up to 20 sites visited in the prior 30 days.

We applied the six-way Brier score directly to stated distributions but used an unbiased estimator from three draws per point for sampled simulators because the plug-in estimate favors sharper simulators with few draws.
Besides category shares we used a regularized multinomial \emph{rate model} based on assistant, time of day and recent activity.
Our \emph{prefix predictor} used gradient boosting with activity counts and text and timing features of the conversation excerpt.
The \emph{panel model} added the person's own earlier first events, counting each only after its hour had closed.
We pinned four confirmatory LLM tests with 98.75\% intervals for a familywise error rate of 0.05, but to enter confirmation a family had to beat category shares on pilot Brier and have at most 0.5\% invalid or missing draws.
Under the panel model's separately pinned rule, the upper 95\% limits for its Brier differences against the rate model and prefix predictor both had to fall below zero.

\paragraph{Paired detection.}
We gave each detector two copies of the same prefix, one with the participant's first event and one with a comparison actor's.
The \emph{projection} keeps a first event that occurs in chat and maps all others to \textquotedblleft{}not in chat,\textquotedblright{} whereas the \emph{cross-channel view} gives the category and minute of any first event.
In the minute-5 example a chat log would show the later message, but the projection records \textquotedblleft{}not in chat.\textquotedblright{}

We trained a gradient-boosted detector on half the participants and measured recall on the rest at a threshold set to give a 1\% false-positive rate on the evaluated real copies, recomputing the threshold in each bootstrap draw.
Scores tied at the threshold count proportionally, so a constant detector's recall equals its false-positive rate.
We measured the recall gain from projection to cross-channel view with and without minutes (category only).

Under our pinned rule the cross-channel view \emph{exposes} an actor only if the lower 98.75\% limit of the gain reaches 5 points in both comparisons.
If only the comparison with minutes passes, we attribute the gain to timing.
All other results are \emph{inconclusive}.
The rule never certifies realism because the upper limits covered less often than nominal in calibration.
Before interpreting results for any actor we required the detector to pass a gate.
It had to expose a \emph{silence-as-success plant} that copied the participant's chat first events and recorded nothing otherwise.
For a real-versus-real split of participants the 95\% interval for the gain had to include zero and the upper 98.75\% limit had to fall below 5 points.

\paragraph{Stratified shuffle (exploratory).}
To determine whether a detector registers individual-level misfit when aggregate behavior is exactly right, we retained chat first events and permuted off-chat first events (including nothing recorded) within strata.
Each off-chat point received another participant's category and minute, with \ShSame\% of assignments falling back to the same person.
We stratified on the rate model's covariates, merging small cells into coarser strata and restricting donors to the same detector half.

The shuffle preserves every projection and each stratum's off-chat mix exactly while breaking the association between an event and its own prefix.
If the users in our opening example share a stratum and nothing is recorded for the satisfied user, swapping outcomes preserves the search rate but assigns the search to the wrong user.
To score the shuffle itself we used the detector's points with an off-chat first event and forecast each one's category, one of four, from the mix of \emph{other} participants in its stratum and detector half (the \emph{stratum forecast}).
We also built two other actors.
The \emph{swapped next step} gives each off-chat point another participant's off-chat first event with the same assistant, and the \emph{panel actor} samples its first event from the panel model and its minute from that category's observed times.

\section{Web Activity Following a Response}
\label{sec:observe}

\paragraph{Same-task search in Study 1.}
Consider two paraphrased examples.
One user revised a cover letter for a university coaching job and within an hour searched for ways to format a digital cover letter.
Another asked how to price items to net a target amount after a percentage fee, then looked up the market value of a collectible card they were pricing that day.

To estimate how often users continued a task in search, we showed a human annotator the full conversation and up to \SearchCandidateLimit{} candidates for each of \HumanLabeledExits{} exits with at least one retrieved candidate search.
The annotator had access to URLs and web search.
We stratified by agreement between a summary-only gpt-oss judge and the second judge (Sec.~\ref{sec:evaluate}), oversampling disagreements and reweighting to all exits with a candidate (the \emph{candidate frame}).
The annotator found same-task search after \XAucTwoPrevFrame\% \XAucTwoPrevFrameCI{} of these exits.
To bound the rate across all exits we counted exits without candidates as having no search (exploratory).
The lower bound of \XAucTwoPrevCohortLow\% \XAucTwoPrevCohortLowCI{} assumes that no search credited to a later exit concerned the earlier task, and the upper bound of \XAucTwoPrevCohortUp\% \XAucTwoPrevCohortUpCI{} counts every exit with such a search as same-task.

On the same candidate frame the web-grounded judge (\GroundedModel), which opens URLs and searches Google, found same-task search after \HumanGroundedOPct\% of exits (Cohen's $\kappa=\HumanGroundedKappa{}$ \HumanGroundedKappaCI{} with the annotator).
The less expensive primary judge was conservative, labeling \HumanPrimaryOPct\% positive with \HumanPrimarySensPct\% sensitivity and \HumanPrimarySpecPct\% specificity ($\kappa=\HumanPrimaryKappa{}$ \HumanPrimaryKappaCI).

Table~\ref{tab:link} shows that when we used owner-assigned windows the primary judge linked searches to the task more often in the day after exit than on the following day or another active day for the same person.
However, the rate was at least as high the day before the conversation (\PairedPrePct\%).
We therefore rely on the timing-matched comparisons to show that the links are task-specific, since with the search window held fixed we found more links to the task just left than to another task of the same person.
Most exits with same-task search also had a return to chat.
Of held-out forecast exits, \PrevC\% involved a return and \PrevO\% involved same-task search, while only \PrevD\% involved search without a return.
Even when a chat log records the return, it misses the search.

\begin{table}[t]
\caption{Study~1 same-task search rates under primary-judge labels on owner-assigned windows and gaps (pp), with \IntervalPct\% bootstrap intervals resampling people. Rates are unweighted and use different exits from the annotated sample.}
\label{tab:link}
\centering
\small
\setlength{\tabcolsep}{3pt}
\resizebox{\columnwidth}{!}{%
\begin{tabular}{@{}lrr@{}}
\toprule
Window & Linked search & Gap (pp) \\
\midrule
\multicolumn{3}{@{}l}{\emph{Full cohort}} \\
\WindowHours{} h after the exit & \ORealPct\% & \\
Stranger's searches aligned to exit time & \OStrangerPct\% & \\
\midrule
\multicolumn{3}{@{}l}{\emph{Eligible same-person exits}} \\
\WindowHours{} h after the exit & \PairedRealPct\% & \\
Same person, active day \ActiveDayMin--\ActiveDayMax{} days away & \PairedShamPct\% & +\RealMinusShamPP{} \RealMinusShamCI{} \\
Same person, day before the conversation & \PairedPrePct\% & \\
\midrule
\multicolumn{3}{@{}l}{\emph{Timing-matched exits}} \\
\WindowHours{} h after the exit & \CtlAfterPct\% & \\
Same window, different task of same person & \CtlPlaceboPct\% & \CtlMinusPlaceboPP{} \CtlMinusPlaceboCI{} \\
\WindowHours--\WindowEndHours{} h after the exit & \CtlDistancePct\% & \CtlMinusDistancePP{} \CtlMinusDistanceCI{} \\
Same person, another active day & \CtlActivePct\% & \CtlMinusActivePP{} \CtlMinusActiveCI{} \\
\bottomrule
\end{tabular}}
\end{table}

\paragraph{Linked activity during chat silence in Study 2.}
To look for links within the hour without using a model, we considered a search \emph{lexically linked} if the query shared a content word with the conversation, and for retailer visits we required the conversation to name the retailer.
Our placebo was another participant's conversation with the same assistant.

\begin{figure}[t]
\centering
\includegraphics[width=\columnwidth]{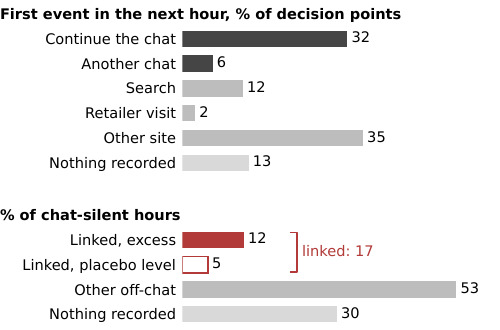}
\Description{Two horizontal bar charts on a common scale. The top shows the distribution of first events in the next hour across decision points. The two chat bars are dark and off-chat bars light. The bottom divides chat-silent hours into excess linked search or retailer visits (solid red), placebo level (red outline), other off-chat activity and nothing recorded. A bracket joins the linked bars.}
\caption{Study~2. Among recorded first events, most occur outside chat, and linked searches or retailer visits exceed placebo levels in chat-silent hours. Top: first events within an hour of a decision point (held-out confirmation). Bottom: chat-silent hours (held-out calibration and confirmation), with linked activity split into the excess over placebo (solid) and the placebo level (outline).}
\label{fig:silence}
\end{figure}

Figure~\ref{fig:silence} shows first events (top) and all activity in chat-silent hours (bottom).
Of those hours, \HOSilentAnyOff\% included recorded web activity.
We found linked searches or retailer visits in \HOLinked\% of chat-silent hours compared with \HOPlacebo\% under the placebo, an excess of \HOHEighteen{} points (98.75\% interval \HOHEighteenCI) with the lower limit above the pinned 5-point threshold.
In the design cohort the excess was \HEighteen{} points.
The excess held before and after a change in data collection.

The excess measures overlap above the level for another person's conversation but does not by itself establish that the task continued, since shared interests and recurring retailers can also contribute.
In an exploratory check we asked Study~1's primary judge to assess searches alone since retailer visits have no query text.
Given truncated context and only lexically selected candidates, it found same-task search in \XJdSameReal\% \XJdSameRealCI{} of linked chat-silent hours compared with \XJdSamePlc\% \XJdSamePlcCI{} under the placebo.
In neither study do we interpret silence as satisfaction or failure.
A rule treating chat silence as success would credit every such hour, even those with linked activity elsewhere.

\section{Predicting User Behavior}
\label{sec:predict}

\begin{figure}[t]
\centering
\includegraphics[width=\columnwidth]{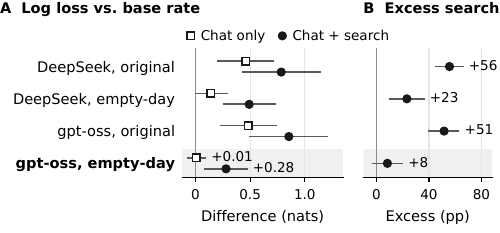}
\Description{Two dot-and-interval panels, one row per simulator and prompt. Panel A plots log loss relative to the refit base rate. For one simulator a chat-only tie becomes a deficit once search is scored. Panel B plots each simulator's excess same-task search over the real rate.}
\caption{Study~1, web-grounded search labels on unrestricted windows, all held-out actor exits. (A)~Log loss relative to the refit base rate (nats per exit). In the bottom row, a chat-only tie (square) becomes a \UnEmptyGptJoinedAbs{}-nat deficit with search (circle). (B)~Paired excess same-task search over the real rate of \XAucThreeNewReal\% (pp). \IntervalPct\% bootstrap intervals resample people with the judged draws held fixed.}
\label{fig:masking}
\end{figure}

\paragraph{Simulated searches in Study 1.}
Can prompted LLMs reproduce this activity?
In Fig.~\ref{fig:masking}B we compare actors and users on all held-out actor exits using web-grounded labels on unrestricted windows.
Users searched for the same task after \XAucThreeNewReal\% \XAucThreeNewRealCI{} of exits.
Under the original prompt DeepSeek searched after \GfOrigDsAllPct\% of exits (excess \XAucThreeNewOrigDsExcess{} pp \XAucThreeNewOrigDsExcessCI) and gpt-oss after \GfOrigGptAllPct\% (excess \XAucThreeNewOrigGptExcess{} pp \XAucThreeNewOrigGptExcessCI).

Although the empty-day prompt reduced both rates, DeepSeek still overproduced search at \GfEmptyDsAllPct\% (excess \XAucThreeNewEmptyDsExcess{} pp \XAucThreeNewEmptyDsExcessCI).
For gpt-oss the rate fell to \GfEmptyGptAllPct\%, leaving an excess of \XAucThreeNewEmptyGptExcess{} pp \UnEmptyGptExcessCI{} that was indistinguishable from zero.

\paragraph{Forecast accuracy in Study 1.}
Under primary labels on unrestricted windows (selected forecasts in Table~\ref{tab:e3}), all \UnLLMArms{} raw prompted forecasters lost to the base rate by \UnRawDeltaMin--\UnRawDeltaMax{} Brier, whereas all \UnRecalN{} recalibrated arms tied it on Brier and chat log loss.
However, \UnRecalSearchWorseN{} of the four lost on search log loss, and recalibrated DeepSeek with activity features also lost on joint log loss.
Recalibrated gpt-oss with activity features (not shown in the table) tied on every term and was the only prompted forecaster whose AUC interval lay above chance (\UnAboveAUC{} \UnAboveAUCCI).
Person history also ranked above chance (\UnHistAUC{} \UnHistAUCCI).

\begin{table}[t]
\caption{Study~1. Selected forecasts versus the base rate on held-out forecast exits (primary labels, unrestricted windows). The text summarizes all \UnLLMArms{} raw and \UnRecalN{} recalibrated arms. Paired \IntervalPct\% bootstrap intervals resample people. Chat and search differences are log loss in nats. AUC measures ranking by $P(O)$. $^{*}$Prompt includes owner-assigned base rates; paired with the base rate on exits with every variant.}
\label{tab:e3}
\centering
\footnotesize
\setlength{\tabcolsep}{3pt}
\resizebox{\columnwidth}{!}{%
\begin{tabular}{@{}lrrrrr@{}}
\toprule
Forecast arm & Brier & $\Delta$Brier & $\Delta$ chat & $\Delta$ search & AUC$_O$ \\
\midrule
Base rate & 0.64 & --- & --- & --- & 0.50 \\
Person history & 0.63 & $-$0.02 [$-$0.05, 0.02] & +0.01 [$-$0.03, 0.04] & $-$0.03 [$-$0.07, 0.02] & 0.66 \\
gpt-oss & 0.82 & +0.18 [0.10, 0.26] & +0.22 [0.10, 0.35] & +0.26 [0.15, 0.38] & 0.47 \\
\enspace + activity & 0.82 & +0.17 [0.09, 0.26] & +0.19 [0.07, 0.33] & +0.28 [0.11, 0.45] & 0.61 \\
\enspace recalibrated & 0.65 & +0.00 [$-$0.02, 0.02] & $-$0.01 [$-$0.02, 0.01] & +0.03 [0.004, 0.06] & 0.51 \\
DeepSeek & 0.80 & +0.16 [0.07, 0.24] & +0.29 [0.15, 0.44] & +0.06 [$-$0.02, 0.13] & 0.47 \\
\enspace + base rates$^{*}$ & 0.79 & +0.14 [0.07, 0.22] & +0.20 [0.06, 0.36] & +0.12 [0.05, 0.19] & 0.46 \\
\enspace recalibrated & 0.65 & +0.01 [$-$0.01, 0.02] & $-$0.01 [$-$0.02, 0.01] & +0.04 [0.01, 0.07] & 0.37 \\
\bottomrule
\end{tabular}}
\end{table}

\begin{table}[t]
\caption{Six-way Brier in Study~2 (lower is better). Minus shares subtracts the score of category shares on the same points from the forecaster's score, with positive values favoring shares. Scores are not comparable across cohorts.}
\label{tab:brier}
\centering
\small
\setlength{\tabcolsep}{3pt}
\resizebox{\columnwidth}{!}{%
\begin{tabular}{@{}llrrr@{}}
\toprule
Forecaster & Data & Brier & Shares & Minus shares \\
\midrule
Panel model & held-out confirmation & \CfBrierA & \CfBrierMarg & \CfAMarg \\
\quad prefix predictor & held-out confirmation & \CfBrierHGB & \CfBrierMarg & -- \\
\quad rate model & held-out confirmation & \CfBrierRate & \CfBrierMarg & -- \\
DeepSeek, sampled & held-out pilot & \PilotBrDS & \PilotBrMarg & \PilotDS \\
gpt-oss, sampled & held-out pilot & \PilotBrGO & \PilotBrMarg & \PilotGO \\
DeepSeek, stated probabilities & design & \PScBrP & \PScBrMarg & \PScaleMarg \\
\bottomrule
\end{tabular}}
\end{table}

\paragraph{Pilot screen in Study 2.}
As Table~\ref{tab:brier} shows, pilot Brier scores exceeded those of category shares on the same points by \PilotDS{} \PilotDSCI{} for \DeepSeekModel{} and \PilotGO{} \PilotGOCI{} for \PrimaryModel.
Both underestimated the share with nothing recorded, by \PilotDSNone{} and \PilotGONone{} points respectively.
DeepSeek continued the chat in \PilotDSCont\% of draws compared with \PilotRealCont\% of real first events, and for gpt-oss the excess was in search (\PilotGOSrch\% versus \PilotRealSrch\%).
Neither passed the screen and no LLM entered confirmation.
On the design cohort DeepSeek came closest when asked for probabilities but still lost to category shares (\PScaleMarg{} \PScaleMargCI) and the rate model (\PScaleRate{} \PScaleRateCI).
In the Brier decomposition its reliability term was ten times that of the rate model (\PRelP{} versus \PRelRate).

\paragraph{Sensitivity to the prompt.}
In Study~1 the two sentences about empty days reduced simulated search rates (web-grounded labels) by \UnPromptShiftDs{} pp for DeepSeek and \UnPromptShiftGpt{} pp for gpt-oss, changes about as large as the observed rate itself.
On the Study~2 design cohort we compared the pinned pilot package with a neutral package.
Across DeepSeek, gpt-oss and gpt-4.1-mini, predictions of nothing recorded rose from \ArmDSNoneO--\ArmGONoneO\% to \ArmMiNoneN--\ArmGONoneN\%, reversing the error for each family and moving about half or more of each family's probability mass (largest total variation distances \FragDS, \FragGO{} and \FragMi{}, respectively).
When we revisited the held-out pilot points (exploratory), the share of draws with nothing recorded rose from \XPrDSONone\% to \XPrDSNNone\% for DeepSeek and from \XPrGOONone\% to \XPrGONNone\% for gpt-oss.
Both errors reversed relative to the observed \XPrRealNone\%, but neither package beat category shares.
We cannot attribute the reversal to wording alone because the packages differed in outcome description, clock information, category labels, option order and requested output.
In both studies, then, whether a simulator looks realistic depends on its prompt as well as its model.

\paragraph{Prior outcomes in Study 2.}
We selected and pinned the panel model on the design cohort and evaluated it once on the confirmation set.
Its gain over the prefix predictor was modest (Brier difference \CfAHGB{} \CfAHGBCI), and the differences against the rate model and category shares were \CfARate{} \CfARateCI{} and \CfAMarg{} \CfAMargCI{}, respectively.
All intervals lay below zero, meeting the pinned success rule, and the mean forecast for each category was within the pinned 0.02 of its observed share (largest gap \CfShareGap).
To examine the additional information in earlier outcomes we replaced only the person's previous first events with those of a matched participant (exploratory), which raised Brier by \HSOwnBrier{} \HSOwnBrierCI.
Neither the pinned nor the neutral prompt supplies these events as labeled outcomes.

\section{Evaluating Simulated Behavior}
\label{sec:evaluate}

\subsection{Does scoring search change the verdict?}

\paragraph{Chat and joint log loss in Study 1.}
Would we reach the same conclusion about an actor if we scored only its returns to chat?
We refit the base rate and person history using web-grounded labels on unrestricted windows, omitting training exits whose changed windows lacked new labels.

On all held-out actor exits, empty-day gpt-oss (Fig.~\ref{fig:masking}A, bottom row) tied the refit base rate on chat-only log loss (difference \XAucThreeNewEmptyGptChat{} nats \XAucThreeNewEmptyGptChatCI).
Only when we included same-task search did we detect a difference for this actor, whose joint log loss exceeded the base rate's by \UnEmptyGptJoinedAbs{} nats per exit (\IntervalPct\% CI \XAucThreeNewEmptyGptJoinedCI).
Estimated directly as a paired difference, the increase in its relative loss from adding search was \UnEmptyGptShift{} nats \UnEmptyGptShiftCI.
Labeling the omitted training exits gave a joint deficit of \NdFullLabels{} \NdFullLabelsCI.
Adding search increased every actor's loss relative to the base rate by \UnShiftMin--\UnShiftMax{} nats per exit.

The overall search rate of empty-day gpt-oss, statistically indistinguishable from people's, hides what it gets wrong.
It searched in \CrSim\% \CrSimCI{} of its simulated returns to chat, compared with \CrReal\% \CrRealCI{} of people's returns (exploratory).
All four actors searched in \CrSimMin--\CrSimMax\% of their returns, so when a simulator came back to the chat it almost always searched as well.

\paragraph{New draws in Study 1 (exploratory).}
With few draws per exit log loss depends on the smoothing constant, and at larger constants the interval for this deficit included zero.
We therefore pinned a second analysis with complete training labels and a mean of about \NdDraws{} new draws per exit from empty-day gpt-oss.
The new draws returned to chat \NdReturnDrop{} points less often than the originals, so under our rule we scored them separately.
An unbiased Brier score, which needs no smoothing, again showed a loss only with search (chat \NdBrierChat{} \NdBrierChatCI, joint \NdBrier{} \NdBrierCI).
The joint log loss deficit was \NdJoint{} \NdJointCI{} at the original constant, up from \NdFullLabels{} on the original draws with the same labels, and its interval excluded zero at all four constants (deficits \NdJointHeavy--\NdJointLight).
The other three actors' new draws also lost at all four.
With more draws, smoothing counts for less and log loss rises for outcomes an actor never generates; the joint Brier deficit barely moved (\NdBrierOld{} on the original draws).

Although the prompt said that the thread stayed quiet for at least \ExitGapMinutes{} minutes after the response, \NdEarlyMin--\NdEarlyMax\% of simulated days with a return included a chat action within that period, possibly in another thread.
Without those days empty-day gpt-oss still lost on joint log loss by \NdClean{} \NdCleanCI{}, and because dropping them removes only days with a return, it then also lost on chat alone (\NdCleanChat{} \NdCleanChatCI).

\paragraph{Reference models and sampling in Study 1.}
Both refits underestimated same-task search (\UnBasePredPct\% for the base rate and \UnHistPredPct\% for history versus \XAucThreeNewReal\% observed) and incurred extra search loss, making the measured deficit against the base rate conservative.
The base rate is the relevant comparison because history ranked searchers at chance on these exits (AUC \UnActHistAUC{} \UnActHistAUCCI).
Against history the interval for empty-day gpt-oss's joint deficit (\XAucThreeNewEmptyGptJoinedHist{} \XAucThreeNewEmptyGptJoinedHistCI) included zero on the original draws but not on the new ones at the original smoothing constant (\NdHist{} \NdHistCI).
Sampling from the base rate itself added \NdControlOld{} nats of joint loss at the original draw budget and \NdControlNew{} at the new one.

\paragraph{Alternative labels in Study 1.}
We used owner-assigned windows throughout this comparison because we did not rerun the other judges on unrestricted windows.
Although web grounding raised observed search from \GsRealPrimaryPct\% to \GsRealGroundedPct\%, both original actors overproduced search under every label source (Table~\ref{tab:judges} shows the others).
All actors did so under a Dawid--Skene consensus of the three judges, fit with the annotator's labels as known truth on annotated exits.

The second judge (a commercial routing service that can send calls to different models) reversed the active-day gap but reported continuation where the annotator found none (\HumanSecondSpecPct\% specificity).
Under either the primary or second judge both empty-day actors matched history on chat, and the third judge (Claude Sonnet) labeled too few exits to resolve the comparison.
The active-day gap persisted with a \LongExitGapMinutes{}-minute exit threshold, and a summary-only judge also found the different-task and next-day gaps.

\begin{table}[t]
\caption{Study~1. Other labels on owner-assigned windows, which undercount real search after exits. Active-day gaps use eligible pairs. Other columns cover all held-out actor exits, except that the third judge labeled only a subset.}
\label{tab:judges}
\centering
\scriptsize
\setlength{\tabcolsep}{1.5pt}
\resizebox{\columnwidth}{!}{%
\begin{tabular}{@{}lrrl@{\hspace{1pt}}r@{\hspace{5pt}}rr@{}}
\toprule
 & Observed & Active-day & & Excess (pp) & \multicolumn{2}{c}{Empty-day actor minus history (nats)} \\
\cmidrule(lr){6-7}
Label source & $P(O)$ & gap (pp) & Actor & orig.\ / empty & chat only & chat + search \\
\midrule
Primary & 17.8\% & +8.6 & DeepSeek & +72 / +44 & +0.14 [$-$0.02, 0.33] & +0.54 [0.24, 0.86] \\
 & & [4.6, 12.5] & gpt-oss & +74 / +32 & $-$0.03 [$-$0.16, 0.08] & +0.39 [0.12, 0.68] \\
\addlinespace
Second & 44.4\% & $-$6.7 & DeepSeek & +49 / +21 & +0.12 [$-$0.03, 0.26] & +0.42 [0.17, 0.67] \\
 & & [$-$13.5, 0.0] & gpt-oss & +44 / +2 & +0.12 [$-$0.03, 0.27] & +0.35 [0.14, 0.56] \\
\addlinespace
Third & 31\% & +6.1 & DeepSeek & +65 / +27 & +0.00 [$-$0.26, 0.23] & +0.06 [$-$0.46, 0.51] \\
 & & [$-$0.5, 12.5] & gpt-oss & +65 / +6 & +0.00 [$-$0.27, 0.20] & $-$0.01 [$-$0.52, 0.44] \\
\addlinespace
Anchored & \AncObservedPct\% & \AncSamePersonPP{} & All & \AncExcessMinPP--\AncExcessMaxPP{} & +\AncChatMin--\AncChatMax{} & +\AncJoinedMin--\AncJoinedMax{} \\
consensus & & \AncSamePersonCI{} & & & & \\
\bottomrule
\end{tabular}}
\end{table}

\subsection{Can a detector register the error?}

A detector that sees the web might still miss a simulator that is right on average and wrong about individuals.
We tested this with constructed actors, some with known errors, rather than LLM draws.

\paragraph{Detector gate in Study 2.}
Table~\ref{tab:detect} shows how recall changed on the confirmation set when we gave the detector access to the off-chat event.
For the plant we obtained a gain of \HOPlant{} points in both comparisons (98.75\% interval \HOPlantCI), compared with \HONull{} points for the real-versus-real split (95\% interval \HONullCIn, 98.75\% interval \HONullCI), so the gate passed.
Under the pinned rule the results are inconclusive for both the panel actor and the swapped next step, which does not preserve strata exactly.

\begin{table}[t]
\caption{Study~2. Recall (\%) at matched 1\% false-positive rate for the pinned gradient-boosted detector on paired confirmation copies (held out, no LLM draws). Gains in points compare cross-channel with projection, with and without minutes (category only). Swap, shuffle and panel actor rows average four seeds (exploratory).}
\label{tab:detect}
\centering
\small
\setlength{\tabcolsep}{3pt}
\resizebox{\columnwidth}{!}{%
\begin{tabular}{@{}lrrrr@{}}
\toprule
Actor & Proj.\ & Cross & Gain & Cat.\ gain \\
\midrule
Silence-as-success plant (gate) & \HOPlantRecA & \HOPlantRecB & \HOPlant & \HOPlant \\
Real-versus-real split (gate) & -- & -- & \HONull & -- \\
Swapped next step & \DetSwRecA & \DetSwRecB & \DetSw & \DetSwCat \\
Stratified shuffle & \DetShRecA & \DetShRecB & \DetSh & \DetShCat \\
Panel actor & \DetActRecA & \DetActRecB & \DetAct & \DetActCat \\
\bottomrule
\end{tabular}}
\end{table}

\paragraph{Paired detection in Study 2.}
The pinned detector cannot learn the stratified shuffle (Sec.~\ref{sec:s2design}) because permuting within each detector split gives every individual feature the same distribution in real and shuffled training copies, leaving its greedy trees no useful first split, so the fitted detector is constant (gain exactly zero).

We therefore pinned two detectors that model the pairing.
The product detector adds the products of every prefix feature with each outcome indicator and with the minute, and the likelihood detector uses the held-out likelihood of the outcome under a six-way forecaster trained on real copies.
Both passed the real-versus-real check (gains \IxXNull{} \IxXNullCI{} and \IxLNull{} \IxLNullCI{} points), and neither detected the shuffle on the evaluation half (\IxXSh{} and \IxLSh{} points).
The product detector's miss is informative because it caught the plant (\IxXPlant{} \IxXPlantCI), whereas the likelihood detector did not at the 1\% false-positive rate (\IxLPlant).

Cross-fitting, which scores every participant out of sample, barely helped.
The product detector reached an AUC of \XShThreeShAUCXB{} (gain \XShThreeShProdDAUC{} \XShThreeShProdDAUCCI), and the likelihood detector gained \XShThreeShLikGain{} \XShThreeShLikGainCI{} recall points.

\paragraph{Scoring real and shuffled outcomes (exploratory).}
Since shuffling leaves chat events unchanged, we scored all confirmation points with off-chat first events by subtracting mean Brier over \XShTwoDraws{} shuffles from Brier on real outcomes.
The difference was \XShTwoBr{} \XShTwoBrCI{} for the panel model (sign-flip $p=\XShTwoBrP$) and \XShTwoPrefixObs{} \XShTwoPrefixObsCI{} for the prefix predictor.

\paragraph{Where the scoring advantage comes from (exploratory, post hoc).}
On the detector's off-chat points the four-category Brier difference between the panel model and the stratum forecast was \ShAminus{} \ShAminusCI{}, of which \XShTwoAMinusStratHGB{} \XShTwoAMinusStratHGBCI{} came from information beyond the strata.
When we redrew outcomes \XShTwoNullReps{} times from each stratum's pooled mix, the stratum forecast scored better in every redraw.

We then compared detection power at matched size, calibrated on independent nulls.
At full sample and full shuffle the panel-model score test had \XShFiveDenomFHundred{} points more power than the cross-fitted detectors \XShFiveDenomFHundredCI.
Giving the detectors its probabilities recovered \XShFiveGainFHundred{} points \XShFiveGainFHundredCI, or \XShFiveShareFHundred\% of the gap (\XShFiveSwapShareFHundred\% with calibration and validation nulls swapped).
The prefix-predictor score, which lacks the person's earlier outcomes, had \XShFiveProperHFHundredNHundredPow\% power.
At full shuffle the advantage therefore comes mostly from what the reference model knows about the person.
With half the outcomes shuffled, both the size and the source of this advantage were uncertain, and with a quarter or less its interval included zero.

\section{Discussion}
\label{sec:discussion}

Whether an evaluation sees a task continue depends on what it records, and chat logs miss same-task search even when the user returns.
Prompted simulators get that search wrong, and changing the prompt moves their rates by about as much as the observed rate or more.
A chat-only score can then report a tie where scoring search finds a loss.
A realism detector can miss a simulator that gives one user's actions to another, since swapping the two users in our opening example reproduces the observed search rate exactly.
At full shuffle, a reference model that knew the person's history let the proper score detect the shuffle, and its forecasts recovered \XShFiveShareFHundred\% of the detectors' power gap, motivating our last checklist item.

\paragraph{Reporting checklist.}
We recommend that authors claiming behavioral validity for a simulator report the following.
\begin{enumerate}
\item \textbf{Coverage.} Specify which actions outside the system are observed, including searches, site visits and use of other assistants, and for how long.
\item \textbf{Linkage.} Describe how actions are linked to tasks and checked against human labels.
\item \textbf{Symmetric labeling.} Use the same judge and rule for real and simulated actions.
\item \textbf{Controls.} Include same-person and timing-matched controls to distinguish task links from bursts of activity.
\item \textbf{Prompts.} Give each full prompt package and its results\supplementnote.
\item \textbf{References.} Report loss against a frequency reference and a person-history model alongside any chat-only score.
\item \textbf{Held-out users.} Evaluate on people unseen during fitting.
\item \textbf{Pre-specified decisions.} State the rules fixed before running, including what counts as inconclusive.
\item \textbf{Conditional control.} Check whether the metric registers individual-level misfit by shuffling outcomes to preserve aggregate behavior while breaking the link to each decision point.
\end{enumerate}
For item 9, keep chat events fixed and permute off-chat first events (category and minute together) across participants within each stratum of a frequency model.
Report the proper-score gap between real and shuffled outcomes for a stratum-only model and for a reference model that knows more about the person than the simulator does.
Give detectors the latter model's forecasts as well.

\paragraph{Limitations.}
Our panel, which is not a random sample of assistant users, covers one country over two short periods, with one assistant's desktop client in Study~1 and desktop and iOS clients in Study~2.
We identified exits and decision points retrospectively, and since the panel can miss activity, the share with nothing recorded is an upper bound on inactivity.
In Study~1 actors planned a day without seeing search results.
Limiting each real window to \SearchCandidateLimit{} retrieved candidates hid continuation on another \RecallFlipPct\% of held-out actor exits (owner-assigned windows).
In Study~2 we miss lexical links when people phrase the same task differently in chat and search.
Our held-out Study~2 LLM evidence comes solely from the pilot.
We evaluated the panel model on one-step forecasts given real earlier outcomes and did not assess session generation.

\section*{Ethics and Human-Subjects Statement}
We conducted a secondary analysis of previously collected, de-identified records of assistant conversations, browsing and search from panelists who opted in and consented to behavioral measurement under the panel provider's terms.
We did not contact participants or change their experience.
Personally identifying fields were removed before any model saw the data, and third-party models processed conversation text and searches as permitted by those terms.
A human annotator labeled a sample.
Because linking a person's AI use to browsing and search is more sensitive than observing either alone, we used the linkage only for aggregate measurement and report only aggregate results.
We paraphrase examples and release no raw conversations, searches, URLs or panel and cohort sizes.
The authors work for a company that sells analytics on how AI assistants mention brands, but no result depends on a product.

\bibliographystyle{ACM-Reference-Format}
\bibliography{references}

\end{document}